\documentclass[aps,prb,reprint,floatfix,nobibnotes,amsmath,amssymb,superscriptaddress, flushbottom]{revtex4-2}

\usepackage{graphicx}
\usepackage{hyperref}
\usepackage{dsfont}
\usepackage{bm}

\newcommand{\beq}{\begin{equation}}
\newcommand{\eeq}{\end{equation}}
\newcommand{\beqa}{\begin{eqnarray}}
\newcommand{\eeqa}{\end{eqnarray}}

\newcommand{\nn}{\nonumber}

\begin{document}

\title{Little-Parks effect in thin superconducting rings and cylinders: diffusive versus ballistic regime}

\author{Francisco Lobo}
\affiliation{Instituto de Ciencia de Materiales de Madrid (ICMM), CSIC, Madrid, Spain}
\author{Elsa Prada}
\affiliation{Instituto de Ciencia de Materiales de Madrid (ICMM), CSIC, Madrid, Spain}
\author{Pablo San-Jose}
\email{pablo.sanjose@csic.es}
\affiliation{Instituto de Ciencia de Materiales de Madrid (ICMM), CSIC, Madrid, Spain}

\date{\today}

\begin{abstract}
The Little-Parks (LP) effect, the oscillation of the superconducting properties of thin rings and cylinders with magnetic flux, is the hallmark of fluxoid quantization.
Its standard description assumes diffusive electrons.
We compare it with the ballistic regime, using self-consistent mean-field theories valid at any temperature: the Usadel theory for diffusive rings and the Hartree-Fock-Bogoliubov theory for clean ones.
In the diffusive regime, the flux breaks Cooper pairs and the LP effect is $h/2e$-periodic.
In a ballistic ring, the flux instead Doppler-shifts the quasiparticles, and the discrete angular-momentum spectrum makes condensates of even and odd fluxoid inequivalent.
The result is an even-odd effect with period $h/e$, which becomes complete in small rings, where only lobes of one fluxoid parity survive.
The lobes end through first-order transitions with hysteresis, an orbital analog of the Clogston-Chandrasekhar limit.
In a ballistic cylinder, axial motion turns each level into a subband, so the even-odd effect survives only as weak resonances.
\end{abstract}

\maketitle

\section{Introduction}

Little and Parks observed that the critical temperature $T_c$ of a thin-walled superconducting cylinder oscillates with the flux $\Phi$ of an axial magnetic field~\cite{Little:PRL62,Parks:PR64}.
The period is the superconducting flux quantum $\Phi_0 = h/2e$, a consequence of fluxoid quantization~\cite{London:50,Byers:PRL61,Deaver:PRL61,Doll:PRL61}: the superconducting phase must wind an integer number of times around the cylinder, and this number is the fluxoid. Tinkham explained the oscillations within Ginzburg-Landau theory~\cite{Tinkham:PR63,Ginzburg:09,Tinkham:96}.
The Little-Parks (LP) effect thus became the textbook demonstration of the $2e$ charge of Cooper pairs.
In cylinders with a radius much larger than the coherence length, superconductivity survives at all flux, but in cylinders with a radius comparable to the coherence length, superconductivity disappears around half-integer flux, called the destructive LP regime~\cite{Schwiete:PRB10}.
This destructive regime has been observed in ultrathin cylinders~\cite{Liu:S01} and in the epitaxial aluminum shells of full-shell hybrid nanowires~\cite{Krogstrup:NM15,Vaitiekenas:S20,Vaitiekenas:PRB20}, where the fluxoid of the shell controls the spectrum, topology and transport of the semiconductor core~\cite{Prada:NRP20,San-Jose:PRB23,Deng:PRL25,Woods:PRB19,Penaranda:PRR20,Paya:PRB24,Giavaras:PRB24,Paya:PRB25,Paya:PRB25a,Valentini:S21,Valentini:N22,Vekris:SR21,Ibabe:NC23,Razmadze:PRB24,Kokkeler:PRL26}.
These shells are highly disordered, with a mean free path of a few nanometers~\cite{Vaitiekenas:PRB20}.
Their LP effect is that of a diffusive superconductor, in which the flux breaks pairs as magnetic impurities do in the Abrikosov-Gor'kov theory~\cite{Abrikosov:JETP61,De-Gennes:P64,Groff:PR68,Skalski:PR64}.
Most of the LP literature assumes this diffusive regime.

The picture should change in clean, ballistic rings.
De Gennes and Tinkham pointed out early on that the analogy with magnetic impurities relies on ergodic electron trajectories.
They added that non-ergodic trajectories lead instead to a state like that of the Bardeen-Cooper-Schrieffer (BCS) theory, with a field-dependent coupling~\cite{De-Gennes:P64}.
In a normal ballistic ring, electrons circulate independently, and their spectrum has the normal-electron period $h/e = 2\Phi_0$.
Whether this period survives in the superconducting state has been debated for small rings~\cite{Loder:NP08,Loder:PRB08,Vakaryuk:PRL08,Wei:PRB08,Juricic:PRL08}.
Wei and Goldbart argued that small clean rings develop $h/e$ oscillations of $T_c$ and discontinuous transitions to the normal state~\cite{Wei:PRB08}, and a recent Ginzburg-Landau expansion isolated the fluxoid-parity contribution to $T_c$~\cite{Tolbatov:arXiv26}.
Both works address $T_c$ through the linearized gap equation.
The discreteness of the spectrum also brings in the physics of ultrasmall superconductors~\cite{Anderson:JPCS59,von-Delft:PR01,Matveev:PRL97,Garcia-Garcia:PRL08}.

Here we compare the two regimes on an equal footing, with self-consistent mean-field theories valid at any temperature.
For diffusive rings we use the Usadel theory~\cite{Kokkeler:PRL26}, which reproduces the known Abrikosov-Gor'kov results; for clean rings we use the Hartree-Fock-Bogoliubov (HFB) theory~\cite{El-Bassem:NPA17,Younes:19,Lobo:PRB25}.
The two regimes differ qualitatively.
In diffusive rings, all observables are $\Phi_0$-periodic, with dome-shaped lobes and continuous transitions to the normal state.
In ballistic rings, the flux Doppler-shifts the quasiparticles without breaking pairs.
The pairing is then constant within each lobe, and the lobes end through hysteretic first-order transitions, an orbital-paramagnetic analog of the Clogston-Chandrasekhar limit~\cite{Clogston:PRL62,Chandrasekhar:APL62}.
Condensates of even and odd fluxoid are inequivalent, which makes the response $h/e$-periodic.
In the destructive regime only lobes of one parity survive, and that parity alternates as the radius changes on the scale of the Fermi wavelength.
Diffusive cylinders behave as rings, but ballistic ones do not: their electrons also move along the axis, which weakens the even-odd effect.

\begin{figure*}
    \includegraphics[width=\textwidth]{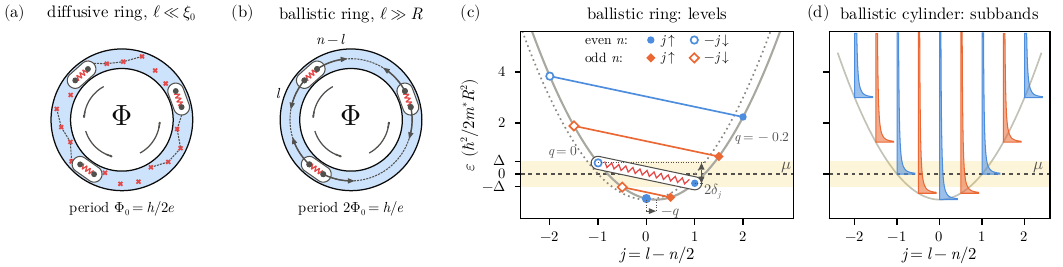}
    \caption{\textbf{Little-Parks rings in the diffusive and ballistic regimes.} (a) Diffusive ring, with mean free path $\ell$ much shorter than the coherence length $\xi_0$: Cooper pairs (white stadiums) random-walk between impurities (red crosses).
The response to the flux $\Phi$ has the period $\Phi_0 = h/2e$.
(b) Ballistic ring, $\ell \gg R$, with $R$ the radius: electrons circulate coherently with well-defined angular momenta $l$, and pair as $(l\uparrow, n-l\downarrow)$ moving in opposite directions (arrows), with $n$ the fluxoid number.
Their spectrum has the period $h/e = 2\Phi_0$.
(c) Electron levels of a ballistic ring with fluxoid $n$ and $k_FR = 1$, where $k_F$ is the Fermi wave vector, versus the angular momentum $j = l - n/2$ relative to the condensate.
Pairs $(j\uparrow, -j\downarrow)$ have integer $j$ for even $n$ and half-integer $j$ for odd $n$, so only one parity can have a pair at the Fermi level $\mu$.
Pairing takes place within the pairing amplitude $|\Delta|$ of $\mu$ (yellow band).
At $\Phi = n\Phi_0$ (dotted parabola) both electrons of a pair have the same energy; otherwise the condensate circulates (solid parabola, fluxoid-flux mismatch $q = -0.2$ in Eq.~\eqref{q}), and the two electrons split by the Doppler shift $2\delta_j$.
(d) Ballistic cylinder with the same $k_FR$, at $q = 0$: axial motion turns each level into a subband whose density of states (shaded) diverges at its edge, and subbands of both parities reach the Fermi level.}
    \label{fig:1}
\end{figure*}

\section{Little-Parks effect in thin rings}
\label{sec:LP}

Consider a thin ring of radius $R$ in an axial magnetic field $B$, which threads it with the flux $\Phi = \pi R^2 B$ [Figs.~\ref{fig:1}(a,b)].
We take its thickness $W$ much smaller than the coherence length and the London penetration depth $\lambda$, with $RW \ll \lambda^2$.
The field in the ring is then the applied one, and the order parameter is uniform across its cross section~\cite{Tinkham:96},
\beq
\label{ansatz}
\Delta(\varphi) = |\Delta| e^{in\varphi},
\eeq
where $\varphi$ is the azimuthal angle and the integer winding $n$ is the fluxoid~\cite{London:50,Tinkham:96}.
A thin-walled cylinder of the same radius obeys the same description.
The condensate circulates with the supercurrent velocity $v_s = \hbar(n - \Phi/\Phi_0)/(2m^*R)$, with $m^*$ the effective electron mass~\cite{Tinkham:96}.
Any integer $n$ is allowed, but the kinetic energy of the supercurrent grows as $(n - \Phi/\Phi_0)^2$, so the ground state takes the integer closest to the flux~\cite{Byers:PRL61,Paya:PRB24}.
In Ginzburg-Landau theory, this kinetic energy lowers the critical temperature as~\cite{Tinkham:PR63}
\beq
\label{TcGL}
T_c(\Phi) = T_c^0\left[1 - \frac{(\xi_0^\mathrm{GL})^2}{R^2}\left(n - \frac{\Phi}{\Phi_0}\right)^2\right],
\eeq
where $T_c^0$ is the critical temperature at zero flux and large radius, and $\xi_0^\mathrm{GL}$ the extrapolated zero-temperature Ginzburg-Landau coherence length.
The result is the scalloped, $\Phi_0$-periodic $T_c$ of the LP effect [dashed line in Fig.~\ref{fig:2}(f)], with maxima at integer flux and cusps at half-integer flux, where $n$ jumps.
In rings smaller than about $\xi_0^\mathrm{GL}/2$, $T_c$ vanishes in windows of flux around half-integer values: this is the destructive regime~\cite{Liu:S01,Vaitiekenas:PRB20,Schwiete:PRB10} [solid line in Fig.~\ref{fig:2}(f)].

Equation~\eqref{TcGL} holds only close to $T_c^0$ and ignores how individual electrons move.
The rest of the paper treats the LP effect at any temperature in the two opposite limits of diffusive and ballistic motion [Figs.~\ref{fig:1}(a,b)].
We normalize energies, temperatures and lengths to the pairing $\Delta_0$, the critical temperature $T_c^0$ and the coherence length $\xi_0$ of the infinite wire (or plane), the $R \to \infty$ limit of the ring (or cylinder), defined for each regime below.

\section{Diffusive ring}
\label{sec:diffusive}

In disordered rings, with mean free path $\ell$ between the Fermi wavelength $\lambda_F$ and the coherence length, $\lambda_F \ll \ell \ll \xi_0, R$, we use the Usadel theory~\cite{Usadel:PRL70,Belzig:SAM99}, which extends Ginzburg-Landau theory to all temperatures (Appendix~\ref{ap:AG}).
The theory also requires the ring not to be localized, which holds in rings with many transverse channels and in thin-walled cylinders such as the aluminum shells of full-shell nanowires~\cite{Vaitiekenas:PRB20}.
For a uniform ring of fluxoid $n$, the flux enters the theory only through the pair-breaking energy~\cite{De-Gennes:P64,Groff:PR68}
\beq
\label{depairing}
\Lambda = \frac{\hbar D}{2R^2}\left(n - \frac{\Phi}{\Phi_0}\right)^2,
\eeq
with $D$ the diffusion constant.
The supercurrent shifts the energies of the two electrons of a pair by opposite amounts, set by their direction of motion relative to the flowing condensate.
This splitting is a Doppler shift.
Impurities reverse the direction of motion at random, so the shifts average out, but their fluctuations dephase the pair at the rate $\Lambda/\hbar$.
Spin flips by magnetic impurities dephase pairs in the same way in the Abrikosov-Gor'kov theory~\cite{Abrikosov:JETP61,Skalski:PR64}, as does any pair breaker in a dirty superconductor~\cite{De-Gennes:P64,De-Gennes:18,Maki:PR65}.
For a uniform ring, the Usadel equations therefore take the Abrikosov-Gor'kov form, with $\Lambda$ in place of the spin-flip rate.
This pair-breaking theory is the standard description of the diffusive LP effect~\cite{De-Gennes:P64,Groff:PR68,Liu:S01,Schwiete:PRB10}.
A thin-walled cylinder behaves identically, since only the azimuthal gradient of its pairing enters.

At zero temperature, the pairing $\Delta$ and $T_c$ vanish when $\Lambda$ exceeds $\Delta_0/2$.
The spectral gap $E_\mathrm{gap}$ closes earlier, at $\Lambda = \Delta_0 e^{-\pi/4}$, and superconductivity is gapless in between~\cite{Abrikosov:JETP61,Skalski:PR64}.
Since $\Lambda$ grows as $(n-\Phi/\Phi_0)^2/R^2$, superconductivity disappears below the radius
\beq
\label{Rdelta}
R_\Delta(\Phi) = 1.887\,|n-\Phi/\Phi_0|\,\xi_0,
\eeq
with $\xi_0 = \sqrt{\hbar D/(2\pi k_BT_c^0)}$ the diffusive coherence length (so that $\xi_0^\mathrm{GL} = \pi\xi_0/2$), and the gap closes below the slightly larger $R_\mathrm{gap}(\Phi) = 1.976\,|n-\Phi/\Phi_0|\,\xi_0$.
At half-integer flux, the destructive regime thus begins below $R_\Delta(\Phi_0/2) = 0.944\,\xi_0$.
At finite temperature, $T_c$ follows from $\ln(T_c^0/T_c) = \psi(\tfrac{1}{2} + \Lambda/(2\pi k_BT_c)) - \psi(\tfrac{1}{2})$~\cite{Abrikosov:JETP61}, with $\psi$ the digamma function, and Appendix~\ref{ap:AG} gives the full gap equation, which we solve numerically.

\begin{figure}
    \includegraphics[width=\columnwidth]{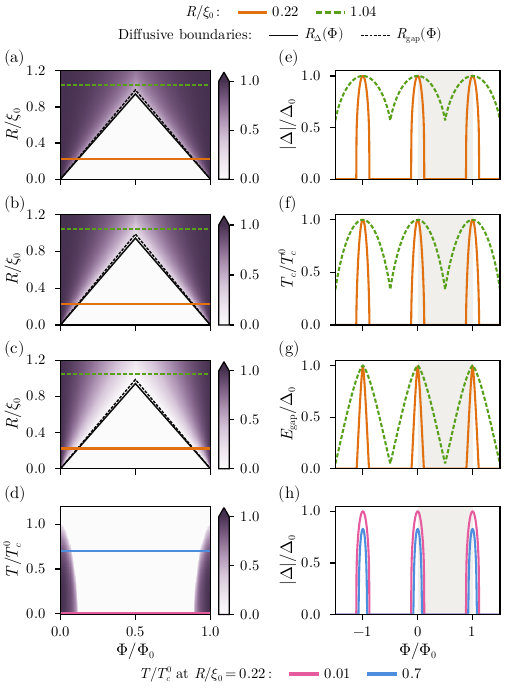}
    \caption{\textbf{Little-Parks effect in diffusive rings and cylinders.} (a) Pairing $|\Delta|$, (b) critical temperature $T_c$ and (c) spectral gap $E_\mathrm{gap}$ versus flux $\Phi$ and radius $R$ (pairing and gap at zero temperature). Solid and dashed black lines mark $R_\Delta(\Phi)$ of Eq.~\eqref{Rdelta} and $R_\mathrm{gap}(\Phi)$. (d) $|\Delta|$ versus flux and temperature at $R = 0.22\,\xi_0$. (e--g) Cuts of (a--c) at the marked radii, $R/\xi_0 = 0.22$ and $1.04$, extended by symmetry beyond the computed window (shaded). (h) Cuts of (d) at the marked temperatures, $T/T_c^0 = 0.01$ and $0.7$.}
    \label{fig:2}
\end{figure}

Figure~\ref{fig:2} shows the result.
The pairing, $T_c$ and the gap are maximal at integer flux, where $\Lambda = 0$, and are depressed symmetrically around half-integer flux.
The boundaries $R_\Delta(\Phi)$ and $R_\mathrm{gap}(\Phi)$ form two nearly coincident triangles between consecutive integer fluxes [black lines in Figs.~\ref{fig:2}(a--c)].
Above the triangles, the flux only depresses superconductivity, and all three quantities oscillate with period $\Phi_0$ [dashed cuts in Figs.~\ref{fig:2}(e--g)].
Inside them, the ring is normal in a window around each half-integer flux, which widens as the radius decreases until only narrow lobes around integer flux survive [solid cuts].
Heating shrinks the lobes continuously [Figs.~\ref{fig:2}(d,h)].
The transitions to the normal state are continuous, in flux and in temperature, whereas the fluxoid switches above the triangles are first order and leave cusps in all three quantities.

Two features matter for the comparison with the ballistic regime.
First, lobes of even and odd fluxoid are identical, because $\Lambda$ depends only on $n-\Phi/\Phi_0$, so the response is strictly $\Phi_0$-periodic.
Second, the flux breaks pairs, which reduces $|\Delta|$, $E_\mathrm{gap}$ and $T_c$ smoothly and together.

\section{Ballistic ring}
\label{sec:ballistic}

\subsection{Doppler shift and fluxoid parity}

We model a clean single-channel ring, $\ell \gg R$, as a tight-binding chain closed into a circle, with an attractive contact interaction of strength $g<0$ (Appendix~\ref{ap:reduction}).
We treat the interaction in the self-consistent HFB mean field~\cite{El-Bassem:NPA17,Younes:19,Lobo:PRB25} and look for solutions with a pairing $\Delta(\varphi)$ of the form of Eq.~\eqref{ansatz}, leaving aside states that spontaneously break the rotational symmetry.
Angular momentum is then conserved, and the Bogoliubov-de Gennes Hamiltonian splits into $2\times 2$ blocks.
Each block pairs an electron of angular momentum $l$ and spin $\uparrow$ with one of angular momentum $n-l$ and spin $\downarrow$ (Appendix~\ref{ap:reduction}),
\beq
\label{hblock}
h_j = \left(\begin{array}{cc}
\bar\varepsilon_j + \delta_j & |\Delta| \\
|\Delta| & -\bar\varepsilon_j + \delta_j
\end{array}\right),
\eeq
where $j = l - n/2$ is the angular momentum of the spin-up electron relative to the condensate, and $-j$ that of its spin-down partner.
The block has the quasiparticle energies $\delta_j \pm E_j$, with $E_j = \sqrt{\bar\varepsilon_j^2 + |\Delta|^2}$.
In the continuum limit, the mean kinetic energy of the two electrons, measured from the Fermi energy $\mu$, and half their energy difference are
\beq
\label{xidelta}
\bar\varepsilon_j = \frac{\hbar^2(j^2+q^2)}{2m^*R^2} - \mu, \qquad
\delta_j = \frac{\hbar^2 jq}{m^*R^2},
\eeq
where
\beq
\label{q}
q = \frac{1}{2}\left(n - \frac{\Phi}{\Phi_0}\right)
\eeq
is the mismatch between fluxoid and flux.

These quantities describe how the condensate and its quasiparticles circulate.
The fluxoid $n$ is the angular momentum of a Cooper pair, $n/2$ per electron.
The flux removes $\Phi/(2\Phi_0)$ from the kinetic angular momentum\footnote{The angular momentum $\hbar l$ of an electron, conjugate to its angle around the ring, is quantized, with $l$ an integer, and does not depend on the flux. Its \emph{kinetic} angular momentum, $m^*vR = \hbar[l - \Phi/(2\Phi_0)]$, with $v$ its velocity, also contains the vector potential; it sets the velocity, and hence the current and the Doppler shift. Unqualified, ``angular momentum'' means the former, in units of $\hbar$.} of every electron, so the condensate circulates with the remainder, $q$ per electron, at the supercurrent velocity $v_s = \hbar q/(m^*R)$ of Sec.~\ref{sec:LP}.
Relative to the condensate, the two electrons of a pair circulate in opposite directions, with momenta $p_j = \pm\hbar j/R$, and form an ordinary BCS pair.
The ring sees their energies shifted by $\delta_j \approx p_jv_s$, the Doppler shift of an excitation carried by a moving medium.
Near the Fermi level, $\delta_j \approx \pm\hbar v_Fq/R$, with $v_F$ the Fermi velocity.

The Doppler shift splits the energies of the two electrons of a pair just as a Zeeman field splits opposite spins [Fig.~\ref{fig:1}(c)].
It leaves the pair intact as long as its two quasiparticle energies $\delta_j \pm E_j$ have opposite signs, $|\delta_j| < E_j$; beyond that, one quasiparticle energy turns negative, so the ground state holds an unpaired electron, and Pauli blocking removes the pair from the condensate.
Disorder would average the Doppler shift out and replace it by the gradual pair breaking of Sec.~\ref{sec:diffusive}.
The clean and diffusive rings thus are analogous to a spin-orbit-coupled superconductor in a Zeeman field, without and with disorder~\cite{Houzet:PRB15}.

The second ingredient is the parity of the fluxoid.
The relative angular momentum $j$ is an integer for even $n$ and a half-integer for odd $n$, so the pairs of the two condensates sit at different energies $\bar\varepsilon_j$ [Fig.~\ref{fig:1}(c)].
As the radius grows at fixed density, these levels cross the Fermi energy one at a time, alternately for the even and the odd condensate.
The even condensate has a pair at the Fermi level when $k_FR = 2\pi R/\lambda_F$ is close to an integer, and the odd one when it is close to a half-integer, with $k_F$ the Fermi wave vector.
Since the flux enters only through $q$, shifting $\Phi$ by $\Phi_0$ requires shifting $n$ by one, which changes its parity.
The response is therefore periodic only under $\Phi \to \Phi + 2\Phi_0$, with the normal-electron period $h/e$.

\subsection{Self-consistent solutions}

The HFB self-consistency condition reduces to a scalar gap equation (Appendix~\ref{ap:reduction}),
\beqa
\label{gapeq}
|\Delta| = F_n(|\Delta|) &\equiv& \frac{|g|}{2\pi R}\sum_j \frac{|\Delta|}{2E_j}\\
&&\times\left[1 - n_F(E_j-\delta_j) - n_F(E_j+\delta_j)\right],\nn
\eeqa
with $n_F$ the Fermi function.
It is the BCS gap equation in a Zeeman field~\cite{Sarma:JPCS63,Lobo:PRB25}, with a Zeeman energy $\delta_j$ that depends on the pair.
The map $F_n$ increases monotonically with $|\Delta|$, and its fixed points are the stationary points of the grand potential (Appendix~\ref{ap:reduction}).
Several of them generally coexist: the normal state, one or more superconducting minima, and unstable solutions between them.
Iterative solvers converge to one of them, depending on the seed, and not necessarily to the equilibrium (Appendix~\ref{ap:numerics}).
Because the problem has a single unknown, we instead locate every fixed point by bisection, for the few fluxoids closest to the flux, and keep the one of lowest grand potential.
The critical temperature $T_c$ is the highest temperature at which this equilibrium is superconducting.

\begin{figure}
    \includegraphics[width=\columnwidth]{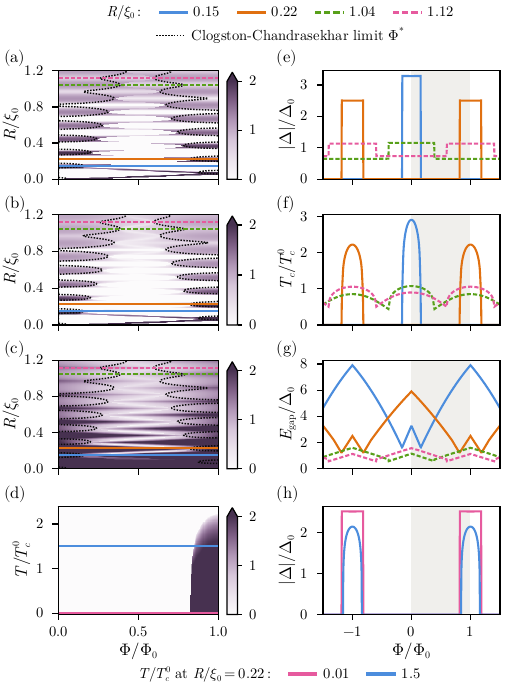}
    \caption{\textbf{Little-Parks effect in ballistic rings.} Same as Fig.~\ref{fig:2} for a clean single-channel ring. Dotted lines mark $\Phi^*$ of Eq.~\eqref{phistar}. Where the ring is normal, (c,g) show the energy of the level closest to the Fermi level. The cuts in (e--g) are taken at $k_FR = 1$, $1.5$, $7$ and $7.5$ ($R/\xi_0 = 0.15$, $0.22$, $1.04$ and $1.12$), where pairs of even or odd fluxoid sit at the Fermi level, and extended to $|\Phi| \le 1.5\,\Phi_0$ using the $h/e$ periodicity. (d) $|\Delta|$ versus flux and temperature at $k_FR = 1.5$, and (h) cuts of (d) at $T/T_c^0 = 0.01$ and $1.5$. Parameters: $\mu = 3$~meV, $m^* = 0.023\,m_e$, $g = -100$~meV\,nm.}
    \label{fig:3}
\end{figure}

\subsection{Results}

Figure~\ref{fig:3} shows the results, for the parameters of the low-density superconducting wires of Ref.~\cite{Lobo:PRB25}.
The infinite wire then has $\Delta_0 = 0.285$~meV, $\xi_0 = \hbar v_F/(\pi\Delta_0) = 158$~nm and $\lambda_F = 148$~nm.
The level spacing of the ring at the Fermi level, $\hbar v_F/R$, exceeds $2.6\,\Delta_0$ for all the radii shown, so the discreteness of the spectrum always matters.

The most striking difference from Fig.~\ref{fig:2} is the even-odd effect.
At small radii, superconductivity survives around even multiples of $\Phi_0$ or around odd ones, but not both [Fig.~\ref{fig:3}(a)].
The surviving parity alternates with the radius, which produces horizontal bands periodic in $k_FR$ and makes the response $h/e$-periodic [solid cuts in Fig.~\ref{fig:3}(e)].
The critical temperature shows the same structure [Figs.~\ref{fig:3}(b,f)].

A critical level spacing explains these bands.
A fluxoid parity is resonant when one of its pairs sits at the Fermi level, and this single pair makes the normal state unstable.
The pairs of the other fluxoid parity then lie midway between levels, at $\pm\hbar v_F/(2R)$, $\pm 3\hbar v_F/(2R)$, and so on.
This off-resonant parity becomes superconducting only if the level spacing is small enough (Appendix~\ref{ap:reduction}),
\beq
\label{dc}
\frac{\hbar v_F}{R} < 2e^{\gamma_E}\Delta_0 \approx 3.56\,\Delta_0,
\eeq
with $\gamma_E$ Euler's constant, that is, only for $R > 0.882\,\xi_0$.
Below this radius, the even-odd effect is complete, except midway between resonances, where both parities are equally detuned and survive; they form the thin bands that cross the destructive region in Fig.~\ref{fig:3}(a).
The destructive regime ends just below this radius, at the last resonance, $k_FR = 5.5$ ($R/\xi_0 = 0.82$), close to the diffusive $R_\Delta(\Phi_0/2) = 0.944\,\xi_0$.
Above $0.882\,\xi_0$, both parities are superconducting, and the even-odd effect fades only slowly [dashed cuts in Fig.~\ref{fig:3}(e)].
Equation~\eqref{dc} is the ring analog of the critical level spacing of ultrasmall grains~\cite{von-Delft:PR01}, a sharp form of Anderson's criterion that superconductivity disappears when the level spacing exceeds the gap~\cite{Anderson:JPCS59}.
As in these grains, a pair at the Fermi level can even raise $|\Delta|$ and $T_c$ above their values in the infinite wire~\cite{von-Delft:PR01,Garcia-Garcia:PRL08}, particularly in the few-electron regime $k_FR \lesssim 1$ ($R/\xi_0 \lesssim 0.15$).

The second difference is the shape of the lobes: they are rectangular, because the flux merely shifts quasiparticle energies without the fluctuations that break pairs in the diffusive ring.
Within each lobe, $|\Delta|$ is independent of the flux, and it changes abruptly at the edges, where the ring switches fluxoid or turns normal [Fig.~\ref{fig:3}(e)].
The gap, instead, decreases linearly, $E_\mathrm{gap} \approx E_j - \hbar v_F|q|/R$, with $E_j$ the energy of the pair closest to the Fermi level: $|\Delta|$ in a resonant lobe and $\sqrt{|\Delta|^2 + \hbar^2v_F^2/(4R^2)}$ in an off-resonant one.
Lobes of alternating parity thus start from different maxima and form an even-odd zigzag [Figs.~\ref{fig:3}(c,g)].
The gap never closes inside a lobe; it is smallest at lobe edges, where it is still at least about $|\Delta|/2$ (Sec.~\ref{sec:clogston}), so the ballistic ring has no gapless regime.

Heating rounds the rectangular lobes [Figs.~\ref{fig:3}(d,h)]: close to $T_c$, their abrupt edges become continuous, and the lobes dome-shaped, like the diffusive ones.

\subsection{Orbital-paramagnetic analog of the Clogston-Chandrasekhar limit}
\label{sec:clogston}

The resonant lobes of Fig.~\ref{fig:3} end abruptly, at a flux $\Phi^*$ where $|\Delta|$ and the gap are still large.
This abrupt end is analogous to the Clogston-Chandrasekhar limit of a superconductor in a Zeeman field~\cite{Clogston:PRL62,Chandrasekhar:APL62}.
There, the field leaves the singlet condensate unchanged, while the normal state lowers its energy through Pauli paramagnetism.
Superconductivity ends, discontinuously, when this paramagnetic gain matches the condensation energy.

In the ballistic ring, the flux plays the role of the Zeeman field.
Consider the ring with $k_FR = 7$ ($R/\xi_0 = 1.04$) at zero temperature.
The time-reversed doublet $l = \pm k_FR$ sits at the Fermi level, and the even condensate pairs it, with $|\Delta| = 1.16\,\Delta_0$.
The flux splits the doublet by the Doppler shift $\pm\hbar v_F\Phi/(2R\Phi_0)$.
The normal ring gains the energy $\hbar v_F|\Phi|/(R\Phi_0)$ by putting both electrons in the lower level, an orbital paramagnetic response carried by its persistent current.
The condensate, in contrast, keeps its energy while no pair is blocked.
The resonant doublet carries most of the condensation energy, about $|\Delta|$, so the lobe ends when the paramagnetic gain reaches $|\Delta|$, at
\beq
\label{phistar}
\Phi^* = \frac{|\Delta| R}{\hbar v_F}\,\Phi_0 = \frac{|\Delta|}{\Delta_0}\frac{R}{\pi\xi_0}\,\Phi_0,
\eeq
which gives $0.385\,\Phi_0$ here, against the numerical $0.39\,\Phi_0$.
Evaluated with the pairing at the center of each lobe, Eq.~\eqref{phistar} matches the edges of all resonant lobes within $0.01\,\Phi_0$ up to $R = 1.12\,\xi_0$ [dotted lines in Fig.~\ref{fig:3}(a)], also where the lobe ends by switching fluxoid rather than turning normal.

The lobe edges are therefore hysteretic first-order transitions, consistent with the discontinuous transitions predicted for clean rings in Ref.~\cite{Wei:PRB08}.

\section{Ballistic cylinder}
\label{sec:cylinder}

\subsection{From levels to subbands}

The electrons of a ballistic cylinder also move along its axis, so each discrete level of the ring becomes a subband, with states at the Fermi level at any radius and flux.
We model the cylinder as a square lattice wrapped around its circumference, with the parameters of Sec.~\ref{sec:ballistic} and a contact attraction chosen so that the infinite plane has the same $\Delta_0$, $\xi_0$ and $\lambda_F$ as the wire (Appendix~\ref{ap:reduction}).
Rings and cylinders are thus compared at equal bulk pairing.
The axial momentum $k_z$ is conserved, and the block structure and the scalar gap equation of Sec.~\ref{sec:ballistic} hold for each $k_z$, with the axial kinetic energy added to the mean energy, $\bar\varepsilon_j \to \bar\varepsilon_j + \hbar^2k_z^2/(2m^*)$.
The Doppler shift $\delta_j$ does not depend on $k_z$, since the flux is axial, and the same method of solution applies.

A subband differs from a level in two ways.
First, its density of states diverges at its edge as $(\varepsilon-\bar\varepsilon_j)^{-1/2}$ and vanishes below it, an asymmetric van Hove singularity [Fig.~\ref{fig:1}(d)].
An edge near the Fermi level still enhances pairing, but more weakly than a level: the enhancement rises steeply as the edge approaches the Fermi level from above, and decays slowly once the edge sinks below it.
Since edges of even fluxoid reach the Fermi level at integer $k_FR$ and those of odd fluxoid at half-integer values, the even-odd effect survives only as weak resonances.

Second, the pairs at the Fermi level carry a spread of Doppler shifts.
In the ring, the only pair there is the resonant doublet, with the largest shift, $\delta_\mathrm{max} = \hbar v_F|q|/R$.
In the cylinder, every occupied subband, $|j| \leq k_FR$, has a pair at the Fermi level, whose electrons move at an angle $\theta$ to the circumference, with $\cos\theta = j/(k_FR)$.
Their shift is $\delta_j \approx p_jv_s = \delta_\mathrm{max}\cos\theta$.

The lobe still ends when the paramagnetic energy of the normal state matches the condensation energy (Sec.~\ref{sec:clogston}).
In the ring, both energies are linear, $2\delta_\mathrm{max}$ and $|\Delta|$; in the cylinder, they are quadratic, $N_0\delta_j^2$ and $N_0|\Delta|^2/2$, with $N_0$ the density of states per spin at the Fermi level~\cite{Clogston:PRL62,Chandrasekhar:APL62}.
The paramagnetic energy is also averaged over $\theta$, which gives $N_0\delta_\mathrm{max}^2/2$, so the two energies match when $\delta_\mathrm{max}$ reaches $|\Delta|$, at
\beq
\label{phistarcyl}
\Phi^*_\mathrm{L} = 2\,\frac{|\Delta| R}{\hbar v_F}\,\Phi_0 = 2\Phi^*.
\eeq
At $\Phi^*_\mathrm{L}$, the largest shift also closes the gap: Eq.~\eqref{phistarcyl} is the Landau criterion for the supercurrent that circulates around the cylinder, $p_Fv_s = |\Delta|$ with $p_F = \hbar k_F$, beyond which the condensate can create quasiparticles at no energy cost~\cite[Sec.~10.1.2]{Tinkham:96}.
The lobe thus ends close to the Landau criterion, again through a first-order transition.
The subband $j = 0$, which exists only for even fluxoid, is the exception: its two electrons differ only in their axial motion, so the flux cannot split them, and they keep the weak Cooper instability of a one-dimensional wire.

\begin{figure}
    \includegraphics[width=\columnwidth]{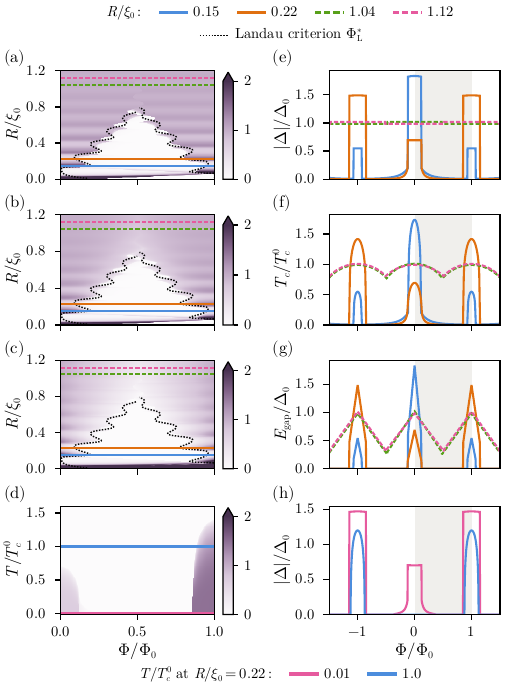}
    \caption{\textbf{Little-Parks effect in ballistic cylinders.} Same as Fig.~\ref{fig:3} for a clean cylinder, normalized to the infinite plane, whose $\Delta_0$, $T_c^0$ and $\xi_0$ coincide with those of the wire. Dotted lines mark the Landau criterion, $\Phi^*_\mathrm{L}$ of Eq.~\eqref{phistarcyl}. The cuts in (h) are taken at $T/T_c^0 = 0.01$ and $1.0$. Parameters as in Fig.~\ref{fig:3}, with $g_2 = -2350.79$~meV\,nm$^2$.}
    \label{fig:4}
\end{figure}

\begin{table*}
\caption{Main differences between the diffusive and ballistic regimes.
The diffusive column applies to rings and cylinders alike.
Fluxoid switches are first order in all cases; transitions refer to low temperature.}
\label{tab:comparison}
\begin{ruledtabular}
\begin{tabular}{llll}
 & Diffusive ($\ell\ll\xi_0$) & Ballistic ring & Ballistic cylinder \\
\hline
Role of the flux & pair breaking & Doppler shift & Doppler shift \\
Lobes of $|\Delta|(\Phi)$ & dome-shaped & rectangular & rectangular \\
Lobe edge & pair breaking & \begin{tabular}[t]{@{}l@{}}Clogston-Chandrasekhar\\analog, $\Phi^*$\end{tabular} & \begin{tabular}[t]{@{}l@{}}Clogston-Chandrasekhar\\analog, near $\Phi^*_\mathrm{L}=2\Phi^*$\end{tabular} \\
Transition to normal state & continuous & first order, hysteretic & \begin{tabular}[t]{@{}l@{}}first order, hysteretic\\(residual pairing for even $n$)\end{tabular} \\
Period & $h/2e$ & $h/e$, strong even-odd effect & $h/e$, weak even-odd effect \\
Destructive regime ends at & $0.944\,\xi_0$ (pair breaking) & $0.82\,\xi_0$ (level spacing) & $0.74\,\xi_0$ (near the Landau criterion) \\
\end{tabular}
\end{ruledtabular}
\end{table*}

\subsection{Results}

Figure~\ref{fig:4} shows the results for the cylinder.
At small radii, the even-odd effect appears as stripes of alternating fluxoid parity [Fig.~\ref{fig:4}(a)], with the asymmetric profile of the van Hove edge.
As the radius grows, so does the number of occupied subbands, $\sim 2k_FR$, which provide states at the Fermi level for either fluxoid.
The resonances therefore fade much faster than in the ring: at $R \approx \xi_0$, the even and odd fluxoids pair almost equally [dashed cuts in Fig.~\ref{fig:4}(e)].
At these radii, the $T_c$ lobes are scalloped like the diffusive ones [dashed cuts in Fig.~\ref{fig:4}(f)]: $T_c$ at $\Phi_0/2$ falls below $T_c^0$, although the zero-temperature pairing there stays close to $\Delta_0$.

Within each lobe, as in the ring, $|\Delta|$ is constant and the gap decreases linearly, but now from $|\Delta|$ in every lobe, $E_\mathrm{gap} \approx |\Delta| - \hbar v_F|q|/R$, because subbands of both parities reach the Fermi level [Fig.~\ref{fig:4}(g)].
The lobes end abruptly, close to the Landau criterion [dotted lines in Fig.~\ref{fig:4}(a)].
Beyond the edge, an odd lobe turns normal, while an even lobe keeps a weak residual pairing from the subband $j = 0$, at most a few tenths of $\Delta_0$, which decays smoothly as the flux grows [solid cuts in Fig.~\ref{fig:4}(e)].
Fluxoid switches are only weakly first order, and they miss half-integer flux even where the $T_c$ lobes look diffusive.
At $k_FR = 7$ ($R/\xi_0 = 1.04$), where the two fluxoids pair almost equally, the switch lies near $0.48\,\Phi_0$, and $|\Delta|$ jumps by about $3\%$.
The switch lies away from $\Phi_0/2$ because the ballistic cylinder is periodic only in $2\Phi_0$; a diffusive ring or cylinder, periodic in $\Phi_0$, switches exactly at $\Phi_0/2$.

The cylinder has the smallest destructive regime of the three systems, up to $R \approx 0.74\,\xi_0$, against $0.82\,\xi_0$ in the ballistic ring and $0.944\,\xi_0$ in the diffusive one [Fig.~\ref{fig:4}(a)].
The Landau criterion sets this radius: at $\Phi_0/2$, the largest Doppler shift, $\hbar v_F/(4R)$, reaches $\Delta_0$ at $R = \pi\xi_0/4 \approx 0.79\,\xi_0$, close to where the lobes collapse.

Heating first destroys the residual pairing and then, as in the ring, makes the lobe edges continuous [Figs.~\ref{fig:4}(d,h)].

\section{Discussion and conclusions}
\label{sec:discussion}

Table~\ref{tab:comparison} summarizes our results.
Its rows follow from the role of the flux, which breaks pairs in the diffusive regime and only Doppler-shifts them in the ballistic one.
Impurity scattering averages the Doppler shifts into pair breaking and makes the microscopic spectrum irrelevant~\cite{De-Gennes:P64}.
In clean systems, the flux acts like a Zeeman field on a singlet, and the discrete spectrum makes condensates of even and odd fluxoid inequivalent.
This even-odd effect doubles the period of the LP oscillations, from $h/2e$ to $h/e$, and the axial motion in a cylinder weakens but does not destroy it.

The classic $T_c(\Phi)$ LP measurements distinguish the regimes only in part.
The destructive regime ends near $\xi_0$ in all three systems, although for different reasons: pair breaking in diffusive systems, the critical level spacing in the ballistic ring and the Landau criterion in the ballistic cylinder.
Only the ballistic ring shows a clear $h/e$ period in $T_c$ [Fig.~\ref{fig:3}(f)], while the $T_c$ lobes of a ballistic cylinder with $R \approx \xi_0$ look diffusive [Fig.~\ref{fig:4}(f)].
Low-temperature measurements reveal the ballistic regime more clearly: a flat pairing within each lobe with a linearly decreasing gap, abrupt, hysteretic lobe edges, weak pairing tails beyond even, but not odd, cylinder lobes [Fig.~\ref{fig:4}(e)], and fluxoid switches away from half-integer flux, set by the $h/e$ period even where the even-odd effect is weak.

The epitaxial aluminum shells of full-shell nanowires are diffusive, and the Abrikosov-Gor'kov theory describes their LP effect quantitatively~\cite{Vaitiekenas:PRB20,Paya:PRB24}.
The ballistic regime requires instead a clean ring with few transverse channels and a level spacing comparable to the gap, $\hbar v_F/R \gtrsim \Delta_0$, that is, $R \lesssim \pi\xi_0$; a cylinder also needs few occupied subbands, $k_FR$ of order one.

Both requirements favor clean, low-density superconductors with long Fermi wavelengths.
The best candidates are graphene systems encapsulated in hexagonal boron nitride, where gates tune $k_FR$ through the carrier density, so that one ring can sweep through the even-odd resonances.
Magic-angle twisted bilayer graphene superconducts up to 1.7~K~\cite{Cao:N18}, and gate-defined rings of it already show the LP effect~\cite{Iwakiri:NC24}.
Rhombohedral graphene multilayers superconduct without a moir\'e superlattice~\cite{Zhou:N21,Han:N25}.
Bernal bilayer graphene superconducts at zero field when proximitized by WS$_2$~\cite{Zhang:N23}, a system proposed for intrinsic Majorana nanowires~\cite{Lobo:PRB25}.
In any of them, an even-odd effect in the LP oscillations of a narrow ring would directly reveal the discreteness of its angular-momentum spectrum.

Superconductivity in these graphene systems may be unconventional, even chiral in rhombohedral multilayers~\cite{Han:N25}.
Our theory assumes spin-singlet $s$-wave pairing, but the Doppler shift and the discrete angular-momentum spectrum behind the even-odd effect do not rely on this assumption.
The HFB theory extends to any pairing that preserves the rotational symmetry of the ring: the pairing then depends on the relative angular momentum, $|\Delta| \to \Delta_j$ (even in $j$ for singlets, odd for triplets), and the Hamiltonian still splits into the blocks of Eq.~\eqref{hblock}, with the same Doppler shifts.
Our results should thus be easy to generalize to such condensates.

The main limitation of our results is mean-field theory, which neglects fluctuations of the pairing.
Fluctuating Cooper pairs already matter in small diffusive rings~\cite{Koshnick:S07,Schwiete:PRL09,Schwiete:PRB10}; they should matter more in single-channel rings, where they may round the first-order transitions found here, and less in cylinders with many occupied subbands.
They should suppress the off-resonant condensate first, since its condensation energy at $R \approx \xi_0$ is only a few percent of that of the resonant one, and thus strengthen the even-odd effect.
Mean-field theory is also only qualitative near the BCS--Bose-Einstein crossover, which our parameters approach, with $\xi_0/\lambda_F \approx 1$, most of all in the few-electron regime.
A second limitation is the grand-canonical ensemble, which ignores the parity of the total electron number; this parity matters in ultrasmall superconductors when the level spacing exceeds the gap~\cite{Matveev:PRL97,von-Delft:PR01}.
We also neglect the Zeeman coupling of the axial field: for $R \sim 100$~nm, one $\Phi_0$ requires $B \sim 70$~mT, a Zeeman energy of a few $\mu$eV, far below $\Delta_0$.

The HFB self-consistency of the ballistic ring and cylinder reduces exactly to a monotonic scalar map, which let us find and classify all its fixed points and avoid the instabilities of accelerated iterations in multistable problems.
We expect the same strategy to serve other self-consistent problems with continuous symmetries.

For six decades, the LP effect has been the textbook demonstration that the superconducting charge is $2e$.
Our results show that, in clean and narrow rings, it can also reveal how electrons move.
An $h/e$ period in a superconductor, with flat pairing lobes that end abruptly, would signal ballistic motion and the discrete angular-momentum spectrum beneath the condensate.

\acknowledgements
We thank Tim Kokkeler, Mateo Uldemolins and Sebastian Bergeret for enlightening discussions.
This research was supported
by Grants PID2021-122769NB-I00 PRE2022-104373 and PID2024-161665NB-I00, and the Severo Ochoa Centers of Excellence program (CEX2024-001445-S) funded by
MICIU/AEI/10.13039/501100011033, “ERDF A way of
making Europe” and “ESF+”.

\section*{AI Use Disclosure}
We used Claude Opus 5.5 (Anthropic), through the Claude Code assistant, in preparing this manuscript.
It proposed revisions of the text for clarity and concision, checked numerical values and statements in the text against our simulation code and data, checked the bibliography, and wrote the plotting code of Fig.~\ref{fig:1} and of revisions of the other figures, following our instructions.
The authors directed each change, reviewed and verified all AI-generated text, code and figures, and take full responsibility for the content of this paper.

\bibliography{biblio}

\appendix

\section{Usadel theory of the diffusive ring}
\label{ap:AG}

The Usadel theory rests on two approximations, which together require $\lambda_F \ll \ell \ll \xi_0, R \ll \xi_\text{loc}$, with $\xi_\text{loc}$ the localization length.
The quasiclassical approximation integrates the Gor'kov Green's function over the kinetic energy, which removes its oscillations on the scale of $\lambda_F$~\cite{Eilenberger:ZPA68}, and it neglects quantum interference between scattering paths.
It therefore needs a large dimensionless conductance, $G \sim \xi_\text{loc}/(2\pi R) \gg 1$, with $\xi_\text{loc} \sim N\ell$ in a ring with $N$ transverse channels~\cite{Beenakker:RMP97}; otherwise the ring is localized~\cite{Abrahams:PRL79,Evers:RMP08}.
In a thin-walled cylinder, a two-dimensional film, $\xi_\text{loc}$ grows exponentially with $\ell/\lambda_F$, so the condition holds whenever $\lambda_F \ll \ell$.
The diffusive limit, $\ell \ll \xi_0, R$, makes the quasiclassical Green's function nearly isotropic, so that it reduces to its average over the Fermi surface, $\hat g_{i\omega}(\bm r)$~\cite{Usadel:PRL70}.

The function $\hat g_{i\omega}$ is a $2\times 2$ matrix in Nambu space that depends on position and on the Matsubara frequencies $\omega = (2m+1)\pi k_BT$, with $m$ an integer~\cite{Eilenberger:ZPA68,Usadel:PRL70,Belzig:SAM99}.
It obeys the Usadel equation
\beq
\label{Usadel}
D\sum_\nu \hat{\mathcal{D}}_\nu\left(\hat g_{i\omega}\hat{\mathcal{D}}_\nu\hat g_{i\omega}\right) - \left[\omega\hat\tau_3 + \hat\Delta, \hat g_{i\omega}\right] = 0,
\eeq
with the normalization $\hat g_{i\omega}^2 = \mathds{1}$, which restores the information lost in the integration over kinetic energy~\cite{Eilenberger:ZPA68}.
Here $\hat{\mathcal{D}}_\nu = \partial_\nu + ieA_\nu[\hat\tau_3, \cdot\,]$ is the covariant derivative along the direction $\nu$, with $A_\nu$ the vector potential, $\hat\tau_i$ are the Pauli matrices in Nambu space, and $\hat\Delta$ is the off-diagonal pairing matrix.
The normalization lets us parametrize $\hat g_{i\omega}$ with a single Riccati amplitude $\gamma_\omega(\bm r)$~\cite{Schopohl:PRB95},
\beq
\label{Riccati}
\hat g_{i\omega} = \begin{pmatrix} g_{i\omega} & f_{i\omega} \\ f_{i\omega}^* & -g_{i\omega} \end{pmatrix} = \frac{1}{1+|\gamma_\omega|^2}\begin{pmatrix} 1-|\gamma_\omega|^2 & 2\gamma_\omega \\ 2\gamma_\omega^* & |\gamma_\omega|^2-1 \end{pmatrix},
\eeq
where $g_{i\omega}$ and $f_{i\omega}$ are the normal and anomalous components.
The pairing follows from the gap equation $\Delta(\bm r) = \lambda N_0 2\pi k_B T\sum_{\omega>0}^{\omega_D} f_{i\omega}(\bm r)$~\cite{Belzig:SAM99,Kokkeler:PRL26}, with $\lambda N_0$ the dimensionless coupling, $N_0$ the normal density of states per spin at the Fermi level, and $\omega_D$ the Debye frequency.

Following Ref.~\cite{Kokkeler:PRL26}, we obtain the equilibrium as the minimum of the grand-potential functional~\cite{Rainer:PRB76,Virtanen:PRB20,Virtanen:PRB25}
\beqa
\label{OmegaUsadel}
\tilde\Omega[\gamma] &=& \int d^d\tilde r \left(-\frac{|\tilde\Delta[\gamma]|^2}{2\lambda N_0}\right.\\
&&\left. + \tilde T\sum_{\tilde\omega>0} \frac{\sum_\nu|\tilde{\mathcal{D}}_\nu \gamma_{\tilde\omega}|^2 - 2\tilde\omega\,(1+|\gamma_{\tilde\omega}|^2)}{(1+|\gamma_{\tilde\omega}|^2)^2}\right),\nn
\eeqa
where $\tilde\Delta[\gamma] = \lambda N_0\tilde T\sum_{\tilde\omega>0} 2\gamma_{\tilde\omega}/(1+|\gamma_{\tilde\omega}|^2)$ imposes the self-consistency and $d$ is the number of spatial dimensions.
Tildes denote units of energy $\delta\omega = 2\pi k_BT_c^0$, length $\xi_0 = \sqrt{\hbar D/\delta\omega}$ and temperature $T_c^0$, in which the bulk pairing is $\Delta_0 = 1.764\,k_BT_c^0 = 0.2807\,\delta\omega$.
Gradient methods such as the limited-memory Broyden-Fletcher-Goldfarb-Shanno (L-BFGS) method minimize Eq.~\eqref{OmegaUsadel} directly, also in non-uniform geometries~\cite{Kokkeler:PRL26}.

In a uniform ring, the rotational symmetry implies $\gamma_{\tilde\omega}(\varphi) = \gamma_{\tilde\omega}e^{in\varphi}$, and the gradient term becomes $(n - \Phi/\Phi_0)^2(\xi_0/R)^2|\gamma_{\tilde\omega}|^2$.
For a given $\Delta$, the stationarity conditions then decouple into one equation per frequency, $\omega f_{i\omega} - \Delta g_{i\omega} + \Lambda f_{i\omega}g_{i\omega} = 0$, with $f_{i\omega}$ and $g_{i\omega}=\sqrt{1-f_{i\omega}^2}$ real in the gauge $\Delta > 0$ and $\Lambda$ the pair-breaking energy of Eq.~\eqref{depairing}.
It is the equation of a uniform superconductor with magnetic impurities~\cite{Abrikosov:JETP61,Skalski:PR64}, and the same equation follows from inserting the ansatz into Eq.~\eqref{Usadel}.
It has a single physical root $0 < f_{i\omega}(\Delta) \le 1$, also in the gapless regime $\Lambda > \Delta$.
We insert it into the gap equation and subtract the same equation for the bulk at $T_c^0$, where $\Lambda = 0$ and $f_{i\omega}/\Delta \to 1/\omega$, which eliminates $\lambda N_0$ and $\omega_D$.
Adding and subtracting $2\pi k_BT\sum_\omega 1/(\omega+\Lambda)$ and letting $\omega_D \to \infty$ gives
\beqa
\label{gapTc0}
\ln\frac{T_c^0}{T} &=& \psi\left(\frac{1}{2}+\frac{\Lambda}{2\pi k_BT}\right) - \psi\left(\frac{1}{2}\right)\nn\\
&& + 2\pi k_BT\sum_{\omega>0}\left[\frac{1}{\omega+\Lambda} - \frac{f_{i\omega}(\Delta)}{\Delta}\right].
\eeqa
The digamma functions collect the large-frequency behavior $f_{i\omega} \approx \Delta/(\omega+\Lambda)$, so the summand decays as $\omega^{-3}$.
At $T_c$, where $\Delta \to 0$, the sum vanishes, which gives the $T_c$ of Sec.~\ref{sec:diffusive}.
At zero temperature, the sum becomes an integral over $x = \omega/\Delta$, and Eq.~\eqref{gapTc0} reduces to $\ln(\Delta/\Delta_0) = -P(\Lambda/\Delta)$, with
\beq
\label{Pint}
P(\zeta) = \int_0^\infty dx\left[\frac{1}{\sqrt{1+x^2}} - f(x)\right],
\eeq
where $f(x)$ solves $xf - g + \zeta fg = 0$.
The integral is elementary~\cite{Skalski:PR64},
\beqa
\label{AG}
P(\zeta) &=& \frac{\pi}{4}\zeta \hspace{4.25cm} (\zeta \le 1),\\
P(\zeta) &=& \mathrm{arccosh}\,\zeta - \frac{\sqrt{1-\zeta^{-2}}}{2} + \frac{\zeta}{2}\arcsin\frac{1}{\zeta} \quad (\zeta > 1),\nn
\eeqa
and the spectral gap is $E_\mathrm{gap} = (\Delta^{2/3}-\Lambda^{2/3})^{3/2}$ for $\Lambda<\Delta$ and zero otherwise~\cite{Skalski:PR64}.
Both $\Delta$ and $T_c$ vanish at $\Lambda = \Delta_0/2$, and the gap closes at $\Lambda = \Delta_0 e^{-\pi/4}$.
With $\Lambda/\delta\omega = (n-\Phi/\Phi_0)^2\xi_0^2/(2R^2)$, these conditions give $R_\Delta(\Phi)$ of Eq.~\eqref{Rdelta} and $R_\mathrm{gap}(\Phi)$.

At intermediate temperatures, we sum the series of Eq.~\eqref{gapTc0} numerically up to $\omega \approx 100\,\Delta_0$ and the rest analytically.
Expanding the equation for $f_{i\omega}$ in powers of $1/(\omega+\Lambda)$ gives
\beq
\frac{f_{i\omega}}{\Delta} = \frac{1}{\omega+\Lambda} - \frac{\Delta^2}{2(\omega+\Lambda)^3} + \frac{\Lambda\Delta^2}{2(\omega+\Lambda)^4} + O\left[(\omega+\Lambda)^{-5}\right],
\eeq
so the tail of the summand over $\omega \ge (2M+1)\pi k_BT$ sums to
\beq
\frac{\Delta^2\,\zeta\left(3, M+\frac{1}{2}+\rho\right)}{2(2\pi k_BT)^2} - \frac{\Lambda\Delta^2\,\zeta\left(4, M+\frac{1}{2}+\rho\right)}{2(2\pi k_BT)^3},
\eeq
with $\rho = \Lambda/(2\pi k_BT)$ and $\zeta(s,a)$ the Hurwitz zeta function.
Moving the switch point beyond $100\,\Delta_0$ changes $\Delta$ by less than $10^{-7}\Delta_0$.
This scheme refines the asymptotic treatment of Ref.~\cite{Kokkeler:PRL26}, whose tail neglects the shift $\omega \to \omega + \Lambda$ due to pair breaking.
Near the destructive regime, where $\Delta$ depends steeply on the effective coupling, the difference matters: at $R = 0.95\,\xi_0$, $\Phi = \Phi_0/2$ and $T = 0.03\,T_c^0$, neglecting $\Lambda$ beyond $30\,\delta\omega$ gives $|\Delta|/\Delta_0 = 0.214$ instead of $0.181$.

At $T = 0.03\,T_c^0$ and $\Phi = \Phi_0/2$, Eq.~\eqref{gapTc0} gives $|\Delta|/\Delta_0 = 0.181$, $0.294$, $0.392$, $0.454$ and $0.577$ for $R/\xi_0 = 0.95$, $0.96$, $0.975$, $0.99$ and $1.05$.
A direct L-BFGS minimization of Eq.~\eqref{OmegaUsadel} converges to these values as its Debye cutoff grows, to within $3\times 10^{-5}$ at $\omega_D = 10^5\,\delta\omega$.
At zero temperature, Eq.~\eqref{AG} gives $0.196$, $0.305$, $0.401$, $0.462$ and $0.577$, the first three in the gapless branch.

\section{Ballistic ring and cylinder}
\label{ap:reduction}

We model the ring as a tight-binding chain of $N_\varphi$ sites closed into a circle of radius $R$,
\beqa
\label{Hring}
H &=& \sum_{i\sigma}(2t-\mu)\,c^\dagger_{i\sigma}c_{i\sigma} - t\sum_{i\sigma}\left(e^{i\delta\phi}c^\dagger_{i+1\sigma}c_{i\sigma} + \mathrm{h.c.}\right)\nn\\
&& + \,U\sum_i n_{i\uparrow}n_{i\downarrow}.
\eeqa
Here $c_{i\sigma}$ destroys an electron of spin $\sigma$ at site $i$ (angle $\varphi_i = 2\pi i/N_\varphi$), $n_{i\sigma} = c^\dagger_{i\sigma}c_{i\sigma}$, $\mu$ is the Fermi energy measured from the band bottom, $t = \hbar^2/(2m^*a^2)$ is the hopping for a lattice spacing $a = 2R\sin(\pi/N_\varphi)$, and $\delta\phi = \pi\Phi/(N_\varphi\Phi_0)$ is the Peierls phase.
The attraction $U = g/a$ scales with the lattice spacing, which keeps the interaction energy per electron at fixed density, and hence the continuum limit, well defined~\cite{Lobo:PRB25}.
Of the HFB mean field we keep only the pairing $\Delta_i = U\langle c_{i\downarrow}c_{i\uparrow}\rangle$~\cite{Lobo:PRB25}: the Hartree shift is uniform and renormalizes $\mu$, which we absorb into its value, and the Fock term vanishes without spin mixing.

We expand $c_{i\sigma} = N_\varphi^{-1/2}\sum_l e^{il\varphi_i}c_{l\sigma}$. The normal part of Eq.~\eqref{Hring} becomes $\sum_{l\sigma}\varepsilon_l c^\dagger_{l\sigma}c_{l\sigma}$, with
\beq
\varepsilon_l = 2t\left[1-\cos\left(\frac{2\pi}{N_\varphi}\left(l - \frac{\Phi}{2\Phi_0}\right)\right)\right] - \mu,
\eeq
which is periodic under $\Phi \to \Phi + 2\Phi_0$ (with $l \to l+1$).
The pairing $\Delta_i = |\Delta|e^{in\varphi_i}$ couples $c_{l\uparrow}$ only to $c^\dagger_{n-l\downarrow}$, so the Bogoliubov-de Gennes Hamiltonian splits into blocks with diagonal $(\varepsilon_l, -\varepsilon_{n-l})$ and off-diagonal $|\Delta|$.
With $\bar\varepsilon_j = (\varepsilon_l + \varepsilon_{n-l})/2$, $\delta_j = (\varepsilon_l - \varepsilon_{n-l})/2$ and $j = l - n/2$, these are the blocks of Eq.~\eqref{hblock}, with
\beqa
\bar\varepsilon_j &=& 2t\left[1-\cos\frac{2\pi j}{N_\varphi}\cos\frac{2\pi q}{N_\varphi}\right] - \mu,\nn\\
\delta_j &=& 2t\sin\frac{2\pi j}{N_\varphi}\sin\frac{2\pi q}{N_\varphi},\nn
\eeqa
which reduce to Eq.~\eqref{xidelta} in the continuum limit.
The anomalous density $\langle c_{i\downarrow}c_{i\uparrow}\rangle = e^{in\varphi_i}N_\varphi^{-1}\sum_l\langle c_{n-l\downarrow}c_{l\uparrow}\rangle$ has the same winding as the pairing, and the occupation of the two quasiparticle levels of each block gives $\langle c_{n-l\downarrow}c_{l\uparrow}\rangle = -[|\Delta|/(2E_j)][1 - n_F(E_j-\delta_j) - n_F(E_j+\delta_j)]$.
This leads to Eq.~\eqref{gapeq}, with the prefactor $|U|/N_\varphi \approx |g|/(2\pi R)$.

The thermal factor can be written as $\sinh[E/(k_BT)]/\{\cosh[E/(k_BT)] + \cosh[\delta/(k_BT)]\}$, which is non-negative and increasing in $E$, and hence in $|\Delta|$.
Since $|\Delta|/(2E_j)$ also increases with $|\Delta|$, so does every term of $F_n$.
At zero temperature the thermal factor is one for $E_j > |\delta_j|$ and zero for blocked pairs, so $F_n$ jumps upward whenever a pair unblocks.
Writing $\Delta$ for $|\Delta|$, the grand potential of the mean-field Hamiltonian along the family of Eq.~\eqref{ansatz} is~\cite{De-Gennes:18,Sarma:JPCS63}
\beq
\label{Omega}
\Omega_n(\Delta) - \Omega_N = \frac{N_\varphi\Delta^2}{|U|} - k_BT\sum_{j,\pm}\ln\frac{1+e^{-E_{j\pm}(\Delta)/(k_BT)}}{1+e^{-E_{j\pm}(0)/(k_BT)}},
\eeq
with $E_{j\pm} = \delta_j \pm E_j$ and $\Omega_N$ the grand potential of the normal ring, since at $\Delta = 0$ the quasiparticle energies $\{\varepsilon_l, -\varepsilon_{n-l}\}$ do not depend on $n$.
Its derivative is $\partial_\Delta\Omega_n = (2N_\varphi/|U|)[\Delta - F_n(\Delta)]$, so fixed points where $F_n$ crosses the diagonal from above are minima (stable), and those where it crosses from below are maxima (unstable).

The critical level spacing of Eq.~\eqref{dc} follows from the limit $\Delta \to 0$ at zero temperature and $\delta_j = 0$, where the normal state is unstable when $F_n'(0) = (|U|/N_\varphi)\sum_j 1/(2|\bar\varepsilon_j|)$ exceeds $1$.
Near the Fermi level the levels are evenly spaced by $\hbar v_F/R$.
For the off-resonant parity, four pairs share each $|\bar\varepsilon_j| = (m+\frac{1}{2})\hbar v_F/R$, with $m = 0, 1, \dots$, so that the sum up to a cutoff $\varepsilon_c$ is $(2R/(\hbar v_F))[\psi(M+\frac{1}{2}) - \psi(\frac{1}{2})] \approx (2R/(\hbar v_F))\ln(4e^{\gamma_E}M)$, with $M = \varepsilon_cR/(\hbar v_F)$.
The infinite wire has the same density of states, and its gap equation, $1 = (|U|/N_\varphi)(2R/(\hbar v_F))\ln(2\varepsilon_c/\Delta_0)$, fixes the same coupling.
The ring is therefore unstable when $\ln(4e^{\gamma_E}\varepsilon_cR/(\hbar v_F)) > \ln(2\varepsilon_c/\Delta_0)$, which is Eq.~\eqref{dc}, independent of the cutoff.

The cylinder is a square lattice with the same spacing and hopping in both directions, the Peierls phase around the circumference and the onsite attraction $U = g_2/a^2$.
The gap equation of a two-dimensional contact interaction diverges logarithmically with the cutoff, so we fix $g_2 = -2350.79$~meV\,nm$^2$ to give the infinite plane the pairing $\Delta_0$ of the wire.
The plane and the wire then share $\Delta_0$, $\xi_0$ and $\lambda_F$, and their $T_c^0$ agree within $0.4\%$.
Each angular-momentum channel of the cylinder has an effective one-dimensional coupling $|g_2|/(2\pi R)$, much weaker than the $|g|$ of the ring except at $R \lesssim 0.02\,\xi_0$.
The axial hopping adds $2t[1-\cos\theta]$, with $\theta = k_za$, to $\bar\varepsilon_j$ and leaves $\delta_j$ unchanged, so that the gap equation becomes, in the continuum limit,
\beqa
\label{gapeqcyl}
|\Delta| = F_n(|\Delta|) &\equiv& \frac{|g_2|}{2\pi R}\sum_j\int\frac{dk_z}{2\pi}\,\frac{|\Delta|}{2E_{j,k_z}}\\
&&\hspace{-1.2em}\times\left[1 - n_F(E_{j,k_z}-\delta_j) - n_F(E_{j,k_z}+\delta_j)\right],\nn
\eeqa
with $E_{j,k_z} = \sqrt{(\bar\varepsilon_j + \hbar^2k_z^2/(2m^*))^2+|\Delta|^2}$.
Every term is still non-decreasing in $|\Delta|$, and Eq.~\eqref{Omega} holds with the same replacement.

We have validated the reduction against the real-space HFB mean field of Quantica.jl~\cite{San-Jose:26}, evaluated on the full ring with the pairing of Eq.~\eqref{ansatz} imposed on every site.
The two maps agree to a relative precision of $10^{-10}$, and the plain real-space iteration converges to the same fixed points.
For the infinite cylinder, computed with the Schur-complement Green's function of Quantica.jl, the agreement is a few $10^{-8}$, which requires a tolerance of $10^{-12}$ in the density matrix.

\section{Numerical details}
\label{ap:numerics}

Since $F_n$ is non-decreasing, the plain iteration $\Delta_{k+1} = F_n(\Delta_k)$ and its linear mixings converge monotonically to the closest fixed point in the direction of $F_n(\Delta)-\Delta$ at the seed~\cite{Tarski:PJM55}, which need not be the equilibrium.
Anderson mixing~\cite{Walker:SIAM11}, commonly used for HFB problems~\cite{Lobo:PRB25}, can jump across basins of attraction and even converge to unstable solutions, and gradient minimization of the grand potential~\cite{Kokkeler:PRL26} stays in the basin of its seed.
We therefore locate all fixed points instead.

The ring keeps the lattice spacing $a \approx 0.4$~nm of the infinite wire ($\lambda_F/a \approx 370$), so that $N_\varphi \approx 2\pi R/a$ ranges from $25$ to $2970$.
The infinite wire is the ring with $2^{17}$ sites at zero flux, and the infinite plane is the cylinder with $2^{17}$ sites per ring at zero flux.

For each winding $n$, we first bound all fixed points of $F_n$ from above.
Every term of Eq.~\eqref{gapeq} is at most $|U|/(2N_\varphi)$, so that $F_n \le |U|/2$.
Iterating $F_n$ from $|U|/2$ lowers this bound, while every iterate stays above the largest fixed point by monotonicity.
We stop when an iteration lowers it by less than $0.1\%$, or after $60$ iterations, and call the result $\Delta_\mathrm{ub}$.
We then scan the sign of $F_n(\Delta)-\Delta$ on $400$ values of $\Delta$, geometric from $10^{-4}\Delta_\mathrm{ub}$ to $0.05\,\Delta_\mathrm{ub}$ and linear above, starting from its sign at $\Delta \to 0^+$, that of $F_n'(0)-1$.
We refine every sign change by bisection to $10^{-10}$~meV.
The candidate windings are $\lfloor\Phi/\Phi_0\rfloor-1, \dots, \lfloor\Phi/\Phi_0\rfloor+2$.
The two closest to the flux suffice except in the few-electron regime, where the term $q^2$ of Eq.~\eqref{xidelta} can bring a pair of a farther winding into resonance.

The equilibrium is superconducting when the normal state is unstable for some winding, $F_n'(0) > 1$, or when a stable fixed point has $\Omega_n < \Omega_N$.
We bracket $T_c$ by testing this criterion at twelve temperatures and refine it by bisection to $10^{-4}$~meV.

For the cylinder, we integrate over $\theta$ by adaptive quadrature to a relative tolerance of $10^{-9}$, splitting the interval at the Fermi level and at the blocking edges of each subband.
Pairs far above the Fermi level, with $\bar\varepsilon_j > |\delta_j| + 300\max(\Delta, k_BT)$, are neither blocked nor thermally occupied, and we replace their terms by the leading order in $\Delta$, whose integral has a closed form, with a relative error below $6\times 10^{-6}$.
The code and data are available upon reasonable request.

\end{document}